\RequirePackage{fix-cm}
\documentclass{article}
\usepackage{iclr2027_conference,times}

\usepackage{amsmath,amsfonts,bm}

\def\eqref#1{equation~\ref{#1}}

\def\1{\bm{1}}

\DeclareMathAlphabet{\mathsfit}{\encodingdefault}{\sfdefault}{m}{sl}
\SetMathAlphabet{\mathsfit}{bold}{\encodingdefault}{\sfdefault}{bx}{n}

\usepackage{hyperref}
\usepackage{url}
\usepackage{enumitem}
\usepackage{booktabs}
\usepackage{graphicx}
\usepackage{placeins}
\usepackage{multirow}
\usepackage{colortbl}
\usepackage{xcolor}

\title{Rondo: Segment-Level Continuous Batching for Multi-Tenant Flow-VLA Serving}

\author{\textbf{Jiahua Huang}$^{1,4}$\hspace{1.5em}\textbf{Weiwei Lin}$^{1,4}$\hspace{1.5em}\textbf{Wentai Wu}$^{2}$ \\
\textbf{Fang Shi}$^{3}$\hspace{1.5em}\textbf{Yongheng Liu}$^{4}$\hspace{1.5em}\textbf{Yang Wang}$^{5}$ \\[6pt]
$^{1}$South China University of Technology\hspace{1.5em}$^{2}$Jinan University \\
$^{3}$South China Agricultural University\hspace{1.5em}$^{4}$Peng Cheng Laboratory \\
$^{5}$Shenzhen University of Advanced Technology}

\iclrfinalcopy
\begin{document}

\maketitle
\lhead{}\renewcommand{\headrulewidth}{0pt}

\begin{abstract}
Flow-based vision-language-action (VLA) models generate actions via iterative denoising. In multi-tenant serving, diverse robot tasks naturally require varying numbers of denoising steps. However, executing complete trajectories as indivisible units restricts batching efficiency across differing step counts, while per-step continuous batching incurs prohibitive kernel launch and scheduling overheads. We propose \textsc{Rondo}, a serving framework that partitions denoising trajectories into schedulable segments. Adapting resumable execution to Flow-VLAs, \textsc{Rondo} maintains persistent, zero-copy accelerator-resident states without host round-trips. By terminating segments at earliest request completion boundaries, \textsc{Rondo} balances high batch compute amortization against prompt action delivery to satisfy physical robot control cadences. Combined with dynamic remaining-work bucketing, \textsc{Rondo} eliminates segment fragmentation. Evaluated with $\pi_{0.5}$ on 8 Ascend 910C NPUs, \textsc{Rondo} reduces serving latency by up to 73.5\% relative to Native. In real-time closed-loop fleet simulation with up to 48 concurrent robots, \textsc{Rondo} achieves up to $79.1\%$ goal success rate and delivers up to $9.4\times$ higher task completion over round-based baselines (over $15\times$ over monolithic backends), sustaining robust action delivery at scale where baseline systems suffer catastrophic buffer starvation.
\end{abstract}

\section{Introduction}
\label{sec:intro}

Vision-language-action (VLA) models unify multimodal perception, semantic reasoning, and motor control into an end-to-end policy, mapping raw sensory streams into executable action sequences~\citep{pi0,pi05}. In large-scale robot fleet deployments, outfitting each embodied agent with a dedicated high-end accelerator is severely constrained by hardware cost, payload capacity, and thermal dissipation~\citep{cra,SmolVLA}. Consequently, real-world robotic systems increasingly centralize policy inference onto shared accelerator clusters---a paradigm known as \emph{multi-tenant serving}~\citep{Armory,Kairos}. In this shared execution model, unsynchronized request streams from concurrent robots multiplex computing resources without physical hardware partitioning. Server-side queuing delays and serving throughput thereby emerge as the critical bottleneck governing physical control responsiveness, observation freshness, and end-to-end task completion~\citep{Clockwork,rte}.

Recent state-of-the-art VLA models increasingly adopt flow matching or continuous-time diffusion formulations~\citep{flowmatching,diffusion}, generating action chunks through numerical integration over $N$ discrete denoising steps. The step count $N$ directly governs single-request compute cost and serving latency. In multi-tenant robot fleets, heterogeneous step demands arise naturally: reactive maneuvers favor compact denoising horizons for low-latency response, whereas dexterous manipulations require extended horizons for precision. Furthermore, upstream adaptive policies like ProbeFlow~\citep{ProbeFlow} dynamically assign per-request step counts based on scene complexity. Consequently, the serving system must act as an agnostic substrate, faithfully coordinating concurrent, time-varying step distributions on shared accelerators without sacrificing execution fidelity.

Existing serving systems handle iterative generation through two contrasting paradigms, neither of which accommodates multi-tenant Flow-VLAs. On one hand, conventional serving backends like SGLang~\citep{sglang} employ \emph{monolithic batching}. This paradigm imposes a rigid \emph{same-$N$ constraint}, forcing requests with differing step counts into isolated queues. Furthermore, executing entire trajectories in an indivisible loop locks accelerator cores across all denoising steps, precluding mid-trajectory admissions and stranding shorter requests behind longer ones. On the other hand, adapting step-level continuous batching from diffusion serving~\citep{DiT-Serve,FlashPS} allows single-step preemption, but incurs severe host overhead. Frequent kernel launches, KV cache indexing, and tensor regrouping rapidly erode computational gains. More importantly, intermediate denoising latents cannot be executed by physical robots. Realized serving progress occurs only when a request finishes, delivering a usable action chunk and freeing execution slots. Sub-step interruptions that do not alter batch composition therefore introduce redundant scheduling latency without advancing physical control.

Recent systems such as TetriServe~\citep{TetriServe} and GenServe~\citep{GENSERVE} have introduced boundary-aware batching for image/video generation, but target throughput-centric SLO compliance. Embodied VLA serving imposes a stricter constraint: robot actuators require action chunks within real-time deadlines, and delayed delivery directly causes task failure---demanding predictable low-latency delivery beyond throughput maximization. To serve Flow-VLAs efficiently, the system must decouple generation states while aligning scheduling horizons with meaningful completion boundaries.

To address these challenges, we propose \textbf{\textsc{Rondo}}, structuring Flow-VLA serving at multi-step segment granularity for multi-tenant robot fleets. First, adapting resumable iterative generation to Flow-VLAs, \textsc{Rondo} decouples trajectories into persistent, zero-copy accelerator-resident states, pausing and resuming integration across dynamic batches without host-device transfers or numerical drift. Second, \textsc{Rondo} aligns batch execution horizons with the \emph{earliest request completion boundary} ($L(B) = \min_{i \in B} r_i$). Rather than arbitrary fixed step rounds, this completion-driven rule strikes a principled balance between high-efficiency batch compute amortization (avoiding single-step host dispatch storms) and rapid action chunk delivery, replenishing control buffers in time to satisfy physical robot control cadences. Third, to prevent wide step variance from collapsing segment horizons to single steps (\emph{1-step degradation}), \textsc{Rondo} dynamically partitions requests into remaining-work buckets under high load. We evaluate \textsc{Rondo} with $\pi_{0.5}$ on 8 Huawei Ascend 910C NPUs across two complementary regimes. Under theoretical load capacity stress testing with synthetic arrivals, \textsc{Rondo} cuts serving latency by up to 73.5\% relative to Native. In closed-loop fleet simulation under strict real-time control constraints (16--48 concurrent robots on LIBERO), \textsc{Rondo} achieves up to $79.1\%$ goal success rate and delivers up to $9.4\times$ higher task completion over round-based baselines (over $15\times$ over monolithic backends), sustaining reliable action delivery at scale where baseline systems collapse due to buffer starvation.

This paper makes the following contributions:
\begin{enumerate}[leftmargin=1.5em,itemsep=1pt,topsep=1pt,parsep=0pt]
\item \textbf{Zero-copy resumable flow execution tailored for VLA serving.} Adapting resumable iterative generation to Flow-VLAs, we decouple generation trajectories into persistent accelerator-resident states, enabling mid-trajectory preemption and resumption across dynamic batches with zero host round-trips and strict numerical fidelity.
\item \textbf{Completion-boundary continuous batching framework.} We present \textsc{Rondo}, which aligns batch execution horizons with earliest request completion boundaries ($L(B) = \min_{i \in B} r_i$). This design fundamentally balances high-efficiency batch compute amortization against prompt action chunk delivery, satisfying physical robot control cadences while releasing capacity deterministically. Coupled with dynamic remaining-work bucketing, \textsc{Rondo} eliminates 1-step degradation under high load.
\item \textbf{Two-level empirical evaluation.} We evaluate across server-side stress testing and client-side closed-loop fleet simulation with up to 48 concurrent robots. Operating at the serving infrastructure level without model modifications, our experiments isolate scheduling impact on action delivery timeliness across diverse task complexities.
\end{enumerate}

\section{Background and Problem Analysis}
\label{sec:background}

\subsection{From Single-Request Inference to Multi-Robot Shared Serving}
Flow-based vision-language-action (VLA) models generate action chunks through iterative numerical integration across $N$ denoising steps, where $N$ directly governs single-request computation~\citep{pi0,pi05,flowmatching,diffusion}. Existing efficiency optimizations focus primarily on isolated requests~\citep{AdaFlow}. Algorithmic approaches like ProbeFlow~\citep{ProbeFlow} predict adaptive step counts per request, while system frameworks like DistriFusion~\citep{Distrifusion} and PipeFusion~\citep{PipeFusion} parallelize diffusion steps across devices. While these techniques reduce floating-point operations or single-request latency, they do not address the multi-tenant challenge: coordinating concurrent request streams whose step requirements differ and vary over time.

\subsection{Robot-Level Serving and Action Scheduling}
Systems such as Kairos~\citep{Kairos} and Armory~\citep{Armory} schedule requests based on robot-side execution states and action buffer depletion to avoid control starvation. However, their scheduling flexibility is bounded by the backend engine's execution granularity. If the serving backend executes complete trajectories as indivisible, monolithic units~\citep{sglang}, external schedulers cannot preempt or regroup batches during generation. Realizing dynamic scheduling intentions requires an inference engine that exposes intra-trajectory preemption and regrouping boundaries.

\subsection{Continuous Batching in Iterative Denoising}
Continuous batching has evolved from token-level scheduling in autoregressive language models~\citep{Orca,vLLM,Sarathi-Serve} to step-level scheduling in diffusion transformers~\citep{DiT-Serve,FlashPS,TetriServe,GENSERVE}, establishing that generation trajectories need not execute as unbroken units. Among these, TetriServe~\citep{TetriServe} and GenServe~\citep{GENSERVE} demonstrate that segment-level boundaries improve throughput and SLO attainment in media generation. However, their objectives---deadline compliance for asynchronously consumed outputs---differ from embodied serving, where scheduling must align with the earliest \emph{deliverable} action chunk to sustain physical control cadence; delayed outputs cause robot starvation, not queued SLO misses. Unlike image generation, Flow-VLAs produce intermediate latents that cannot be executed by physical robots until all $N$ steps conclude. While per-step continuous batching offers frequent preemption points, triggering rescheduling when no requests arrive or finish introduces redundant host overhead. \textsc{Rondo} structures execution into multi-step segments defined by earliest completion boundaries, striking a principled balance between high-efficiency batch amortization and rapid action chunk delivery to satisfy physical robot control cadences.

\subsection{Problem Analysis: Monolithic vs. Step-Level Batching}
\begin{figure}[!t]
\centering
\includegraphics[trim=0bp 65bp 0bp 135bp,clip,width=\textwidth]{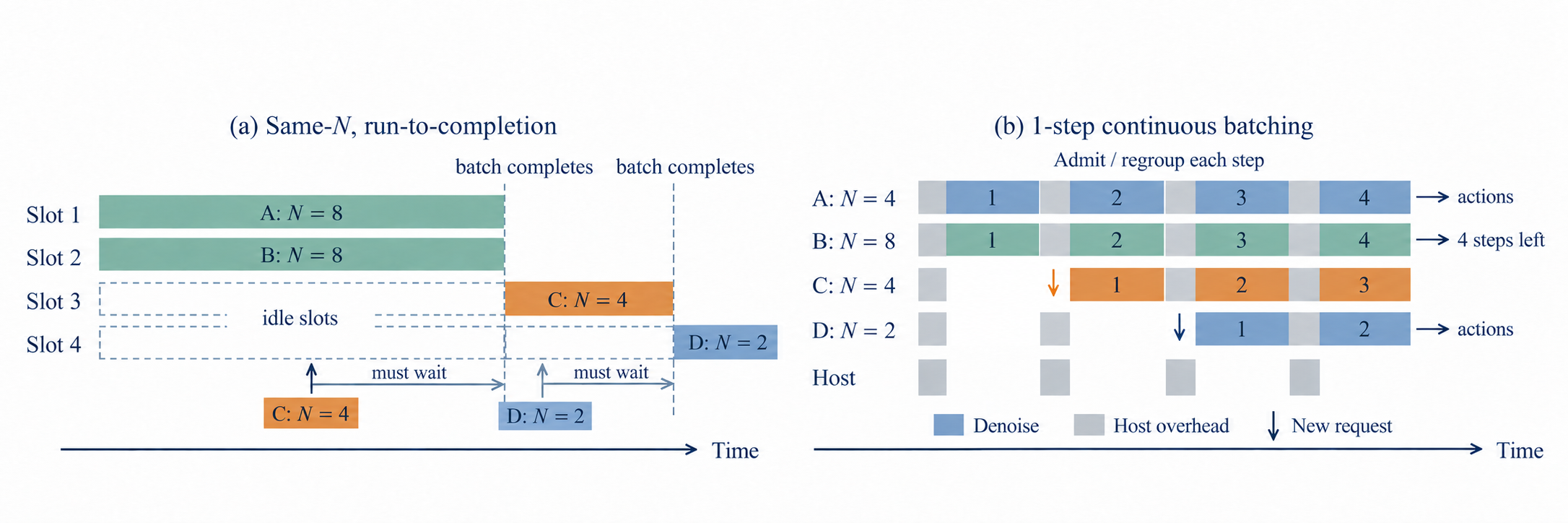}
\caption{Scheduling extremes: (a) monolithic same-$N$ batches leave slots idle and delay new requests; (b) step-level batching admits requests at each boundary but pays host overhead every step. Timelines are schematic.}
\label{fig:batching_motivation}
\end{figure}

\suppressfloats[t]
Figure~\ref{fig:batching_motivation} contrasts two scheduling extremes in iterative denoising. In monolithic same-$N$ batching (Figure~\ref{fig:batching_motivation}a), existing VLA serving backends like SGLang~\citep{sglang} enforce two structural constraints: a \emph{same-$N$ barrier} that segregates requests with differing step counts into isolated queues, and a \emph{monolithic run-to-completion loop} that locks accelerator resources across all $N$ steps. For instance, when a batch occupies only two of four available slots, a shorter request ($N=4$) arriving midway cannot utilize the vacant capacity and must wait until the entire monolithic batch finishes execution (dashed line), causing acute head-of-line blocking under bursty multi-robot traffic.

Conversely, while step-level continuous batching~\citep{DiT-Serve,FlashPS} enables admission at every step boundary, Flow-VLAs generate intermediate latents that cannot be streamed to robot actuators until all $N$ steps finish. Figure~\ref{fig:batching_motivation}b shows C and D joining successive rounds, with gray blocks marking host scheduling overhead (KV collation, kernel re-launches) at every step, even without new arrivals or completions. This frequent interruption can induce premature queuing collapse under high load (timelines are schematic). This motivates \textsc{Rondo}: executing multi-step segments aligned with earliest request completion boundaries to simultaneously amortize host scheduling overhead and promptly deliver finished action chunks to meet physical control cadences.

\FloatBarrier

\section{\textsc{Rondo} Design}
\label{sec:design}

\begin{figure}[!t]
\centering
\includegraphics[width=\textwidth]{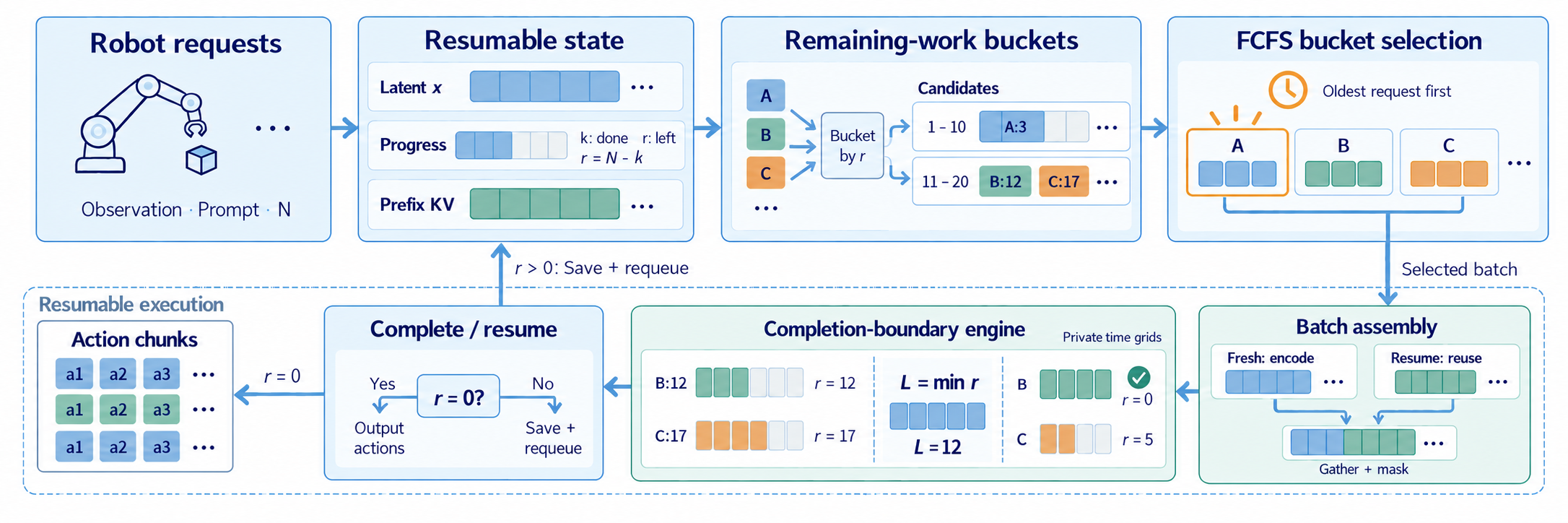}
\caption{Overview of the \textsc{Rondo} serving architecture and execution lifecycle.}
\label{fig:architecture}
\end{figure}

\textsc{Rondo} resolves the tension between whole-trajectory blocking and single-step overhead by operating at the granularity of multi-step segments. By adapting resumable execution to Flow-VLAs with zero-copy device-resident state persistence, \textsc{Rondo} enables intra-trajectory dynamic regrouping while preserving three strict execution invariants: total assigned step counts $N_i$, discrete time integration grids, and precomputed visual-linguistic conditioning representations. For request $i$, $N_i$ is its assigned number of denoising steps, $k_i$ is the number already completed, and $r_i=N_i-k_i$ is the number remaining. These count model integration steps, not robot actions. A fresh request starts at $k_i=0$, $r_i=N_i$; a completed request has $k_i=N_i$, $r_i=0$. As illustrated in Figure~\ref{fig:architecture}, the system is organized into a two-tier pipeline: in the upper row (scheduling tier), persistent request states feed remaining-work candidate organization and FCFS batch selection; in the lower row (execution pipeline), the selected batch is assembled with fresh or cached prefixes, executed to its earliest completion boundary, and routed to client delivery or continuation requeuing (request tiles are schematic).

\subsection{Resumable Flow Execution: Decoupled Per-Request State}
In flow-based VLA policies, synthesizing an action chunk from an initial Gaussian noise sample $x_{i, 0} \sim \mathcal{N}(0, I)$ corresponds to numerically integrating a velocity vector field $v_\theta$ across $N_i$ discrete steps. For request $i$, let $k$ denote its local completed-step count (the current value of $k_i$). Its next update follows Equation~\ref{eq:denoise_step}:
\begin{equation}
\label{eq:denoise_step}
x_{i, k+1} = x_{i, k} + \Delta t_{i, k} \cdot v_\theta(x_{i, k}, t_{i, k}, c_i),
\end{equation}
where $x_{i, k}$ denotes the latent action state, $t_{i, k}$ and $\Delta t_{i, k}$ represent the discrete integration timestep and step size specific to request $i$, and $c_i$ denotes the conditioning representation derived from visual observations and language instructions.

Instead of binding integration progress to batch-level lifetimes, \textsc{Rondo} decouples state management into an explicit per-request state descriptor $S_i$ (Equation~\ref{eq:request_state}):
\begin{equation}
\label{eq:request_state}
S_i = \bigl(x_{i,k_i},\; \mathcal{T}_i,\; c_i,\; N_i,\; k_i,\; r_i\bigr),
\end{equation}
where $\mathcal{T}_i$ is the prescribed integration grid; $k_i$ indexes the current latent and grid position, and $r_i=N_i-k_i$ tracks the remaining work. For example, $N_i=20$ and $k_i=3$ imply $r_i=17$. After a segment of length $L=12$, this request has $k_i=15$ and $r_i=5$, and resumes from its own grid position (Figure~\ref{fig:rondo_mechanisms}a). At each step boundary, intermediate action latents and integration progress advance dynamically, while the conditioning context $c_i$ (vision and language KV embeddings) is read-only and preserved in accelerator memory across batch transitions. When batch regrouping occurs, the runtime updates device tensor views and batch indexing directly in accelerator memory without host-device data transfers or prompt re-encoding.

\subsection{Dynamic Remaining-Work Bucketing}
\label{sec:dynamic_bucketing}

\begin{figure}[!t]
\centering
\vspace{-6pt}
\includegraphics[height=0.27772\textwidth]{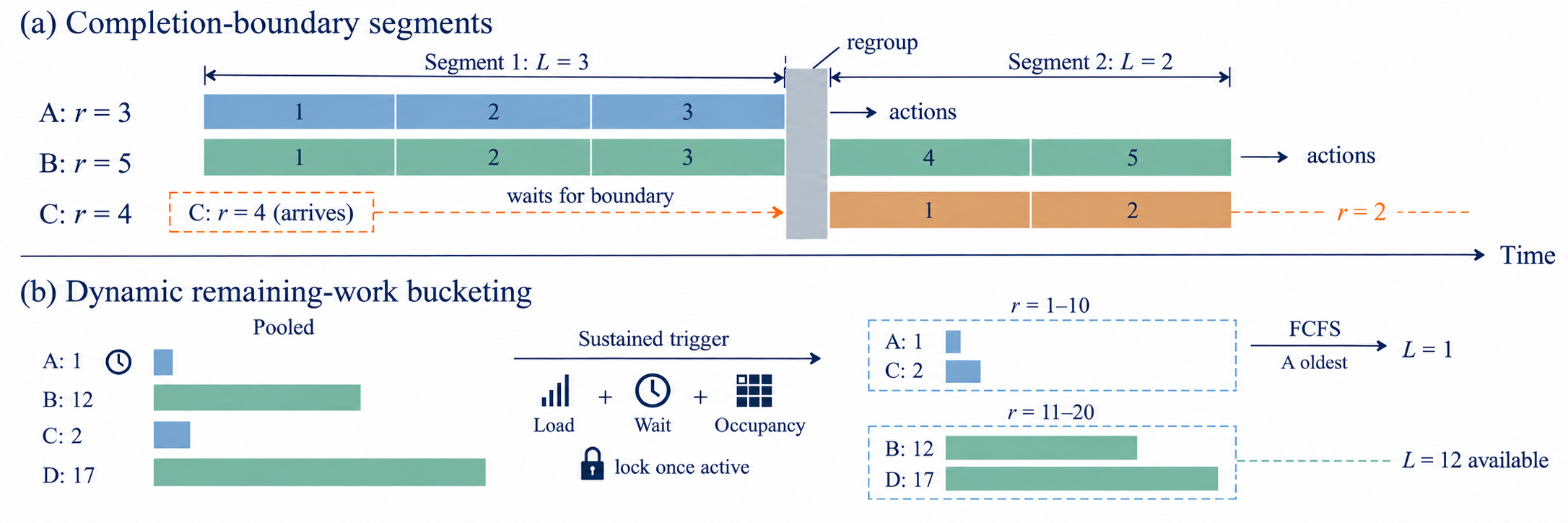}
\vspace{-4pt}
\caption{Schematic \textsc{Rondo} mechanisms. (a) A three-step segment completes A; B resumes with two remaining steps and joins waiting C. (b) Sustained load, waiting time, and occupancy trigger locked remaining-work buckets; FCFS selects the candidate with the oldest original arrival (A here).}
\label{fig:rondo_mechanisms}
\vspace{-10pt}
\end{figure}

While completion-boundary segmentation ($L(B) = \min_{i \in B} r_i$) fundamentally balances batch compute amortization with rapid action delivery for physical control, co-batching requests with widely disparate remaining work can compromise execution efficiency. Specifically, if a request on its final step ($r_i = 1$) is co-batched with requests requiring substantially more steps ($r_i \gg 1$), the batch execution horizon prematurely collapses to a single step ($L(B) = \min_{i \in B} r_i = 1$), re-introducing frequent host scheduling interrupts and eroding compute amortization. While grouping requests into separate remaining-work queues eliminates this degradation, statically partitioning queues under light or moderate traffic fragments the candidate pool: each partition receives too few requests, resulting in overly small batch sizes and low accelerator compute utilization. To balance batch occupancy and segment length, \textsc{Rondo} introduces \emph{dynamic bucketing} (Figure~\ref{fig:rondo_mechanisms}b). It operates in a unified pooled mode under low load to aggregate requests and maximize hardware utilization, and dynamically activates remaining-work partitioning only when arrival pressure and queue depth are sufficient to sustain dense batches within individual buckets.

Let $z\in\{0,1\}$ denote the bucketing state. At each scheduling boundary, fresh requests ($r_i=N_i$) and continuations are assigned an effective bucket identifier
\begin{equation}
\label{eq:bucketing}
\operatorname{bucket}(r_i;z) =
\begin{cases}
0, & z=0,\\
\left\lfloor (r_i-1)/w \right\rfloor, & z=1,
\end{cases}
\end{equation}
where $w$ is the bucket width. In pooled mode, compatible requests can batch across remaining-work ranges. Once bucketing is active, requests batch within their current range; a continuation with $r=17$ that advances to $r=5$ moves from the $11$--$20$ bucket to $1$--$10$ when $w=10$. The candidate organization in Figure~\ref{fig:architecture} illustrates this bucketed mode.

\paragraph{Workload-Driven Adaptive Activation.}
To detect saturation, the scheduler continuously monitors incoming workload intensity:
\begin{equation}
\label{eq:workload_rate}
W_{\text{raw}}(t) = \frac{1}{T_{\text{win}}} \sum_{i \in \mathcal{A}_{\text{fresh}}(t - T_{\text{win}}, t]} N_i,
\end{equation}
where $\mathcal{A}_{\text{fresh}}$ denotes the set of fresh arrivals within a sliding window $T_{\text{win}}$; continuations are excluded to track net external demand. The raw rate is smoothed via an exponential moving average with time constant $\tau_{\text{ema}}$ to yield $\overline{W}(t)$. The controller activates bucketing ($z \leftarrow 1$) when three joint conditions persist for duration $\Delta t_{\text{act}}$: (1) smoothed workload reaches capacity threshold $\overline{W}(t) \ge \theta_{\text{work}}$; (2) queuing delay reaches latency tolerance $\max_{i \in \mathcal{Q}_{\text{ready}}} t_{\text{wait}, i} \ge \theta_{\text{wait}}$; and (3) an \emph{occupancy safeguard} confirms that at least $M_{\text{min}}$ distinct remaining-work buckets contain at least $K_{\text{min}}$ compatible candidate requests. This safeguard prevents premature queue partitioning when arrival volume is high but per-bucket candidate densities are sparse. Once activated, the scheduler employs hysteresis ($\theta_{\text{work}}$ to activate, lower $\theta_{\text{exit}}$ to deactivate) to eliminate thrashing near the operating boundary. Across both pooled and bucketed modes, candidate batches are scheduled in first-come, first-served (FCFS) order based on the arrival timestamp of their oldest pending request (with continuations retaining their original timestamps), guaranteeing fairness and preventing starvation.

Figure~\ref{fig:rondo_mechanisms} illustrates both mechanisms. In (a), A and B have three and five remaining steps, so the selected batch executes a segment of length $L=3$. A completes and exits; B retains two remaining steps and regroups with waiting C, giving the next segment $L'=2$. In (b), requests initially share a pooled candidate set. Sustained workload, waiting-time, and occupancy conditions activate bucketing, operating with hysteresis to prevent thrashing. With $w=10$, requests with $r=1,2$ and $r=12,17$ form separate candidates. Assuming A has the oldest original arrival, FCFS selects its candidate first; the longer-work candidate retains a potential twelve-step segment. Unlike autoregressive token serving~\citep{vLLM,sglang}, intermediate Flow-VLA latents cannot be returned as executable actions.

\section{Implementation}
\label{sec:implementation}

\paragraph{Decoupled Serving Pipeline Stages.}
We adapt resumable iterative generation to multi-tenant Flow-VLAs atop SGLang's \texttt{Pi05Pipeline} (v0.5.19) on 8 Huawei Ascend 910C NPUs (512\,GiB aggregate HBM, $\text{TP}=8$, $\text{DP}=1$) with \texttt{torch-npu} and \texttt{sgl-kernel-npu}, preserving pre-trained weights and native kernels. Three decoupled stage adapters govern request lifecycles: \texttt{VLAPrefixEncodingStage} evaluates ViT visual backbones and LLM conditioning prefixes solely for fresh arrivals ($k=0$), extracting conditioning representations $c_i$; all subsequent continuations ($k>0$) completely bypass prefix encoding and reuse resident KV caches, eliminating prompt re-computation. \texttt{VLAActionDenoisingStage} replaces monolithic sampling loops with a resumable flow engine executing $L(B)$-step segments via in-place Euler forward updates ($x_i \leftarrow x_i + \Delta t_{i,k} \cdot v_\theta$). Finally, \texttt{VLAActionPostprocessStage} unbinds finished requests ($r_i=0$) to dispatch action chunks via HTTP, while requeuing incomplete continuations ($r_i>0$) back to the scheduling candidate pool.

\paragraph{In-Device State Persistence and Distributed Synchronization.}
Each in-flight request binds to a \texttt{SegmentFlowState} tracking latents $x_{i,k}$, integration grid $\mathcal{T}_i$, step counters $(N_i, k_i, r_i)$, and KV contexts. To achieve zero-copy state persistence, intermediate action latents and conditioning KV caches persist directly in device HBM as non-owning tensor views: batch recombination is executed entirely within accelerator memory via \texttt{torch.cat} across batch dimensions without host PCIe transfers. Each request advances along its exact ODE grid points $t_{i,k}$ with step size $\Delta t_i = -1/N_i$, strictly preserving numerical trajectory fidelity without drift. Under tensor-parallel execution ($\text{TP}=8$), Rank 0 serves as the centralized coordinator: it maintains the dynamic bucketing state, selects candidate batches via original-arrival FCFS, and broadcasts compact execution manifests (request IDs, segment length $L(B)$, and padding dimension $T_{\max} = \max_{i \in B} T_i$) to synchronize worker ranks. Fresh requests right-pad prefix lengths to $T_{\max}$ with boolean attention masks. Continuing requests bypass the 50\,ms batch accumulation timeout to prevent queue bubbles.

\paragraph{Profiling-Guided Parameter Calibration.}
Through offline profiling of NPU throughput across step mixtures (2--12\,req/s on $N16$--$48$), we observe a saturation knee at $\approx 190$\,denoising steps/s on 8 Ascend 910C NPUs, where unbucketed queuing begins to accumulate towards the $\approx 270$\,steps/s hardware capacity ceiling. Below 190\,steps/s, pooled batching maximizes occupancy; above it, dynamic bucketing prevents 1-step collapse. We accordingly calibrate the workload activation threshold $\theta_{\text{work}} = 190$\,steps/s (deactivation $\theta_{\text{exit}} = 160$\,steps/s, sliding window $T_{\text{win}} = 10$\,s, $\tau_{\text{ema}} = 5$\,s), queuing delay tolerance $\theta_{\text{wait}} = 0.5$\,s, occupancy safeguard $K_{\text{min}} = 8$ ($M_{\text{min}} \ge 2$), and bucket widths $w=10$ ($N2$--$16$) and $w=16$ ($N4$--$32$ and $N16$--$48$).

\section{Empirical Evaluation}
\label{sec:eval}

\subsection{Experimental Methodology and Setup}
\label{sec:setup}

\paragraph{Hardware.}
All experiments run on 8 Huawei Ascend 910C NPUs (64\,GiB HBM each, 512\,GiB aggregate; $\text{TP}=8$, $\text{DP}=1$) hosted on dual HiSilicon Kunpeng 920 CPUs under openEuler 22.03. Serving engine: SGLang v0.5.19, PyTorch v2.10.0, \texttt{torch-npu}, \texttt{sgl-kernel-npu}; max batch size 32.

\paragraph{Policy and Tasks.}
We evaluate $\pi_{0.5}$~\citep{pi05} fine-tuned on LIBERO~\citep{LIBERO} (built on Robosuite~\citep{robosuite} and MuJoCo~\citep{MuJoCo}), comprising four task suites: \emph{Spatial}, \emph{Object}, \emph{Goal}, and \emph{Long-Horizon} (10 tasks per suite; Section~\ref{sec:setup}).

\paragraph{Workloads.}
Two step distributions: (i)~an 8-tier spectrum $N \in \{2, 4, \dots, 16\}$ (\emph{$N2$--$16$}), and (ii)~a wide spectrum $N \in \{16, 20, \dots, 48\}$ (\emph{$N16$--$48$}) for open-loop testing ($N \in [4, 32]$ for closed loop). Evaluated under: (1)~synthetic Poisson stress tests (12--22\,req/s for $N2$--$16$; 4--10\,req/s for $N16$--$48$); and (2)~closed-loop fleet simulation with 16--48 concurrent robots across four suites at two control rates per workload ($N2$--$16$: 7.5 and 10.0\,Hz; $N4$--$32$: 4.5 and 6.5\,Hz).

\paragraph{Baselines.}
(1)~\textbf{Native}~\citep{sglang}: standard SGLang with same-$N$ monolithic batching. (2)~\textbf{Round-$K$} ($K \in \{1, 5, 10\}$): fixed-$K$-step round-based scheduling~\citep{TetriServe}, where Round-1 represents step-level continuous batching ($L=1$)~\citep{DiT-Serve}. (3)~\textbf{Kairos}~\citep{Kairos}: robot-side priority scheduling atop a monolithic backend (evaluated in closed loop).

\paragraph{Closed-Loop RTC Protocol.}
Each robot buffers 50 actions, querying asynchronously $\ge 20$ action ticks ($\Delta t_\text{action}=1/\text{Hz}$) after the prior request provided none is pending. Upon response, the client time-aligns the new prediction and switches buffers; buffer exhaustion triggers a hold action (OSMesa CPU rendering).

\paragraph{Evaluation Metrics.}
We evaluate: (1)~\textbf{Latency and Drops} for open-loop capacity, measuring mean, P80, and P95 response latencies along with client drop counts; (2)~\textbf{Goal SR}, the fraction of closed-loop episodes achieving task success within the horizon limit; and (3)~\textbf{Cadence SR}, the fraction of episodes where action chunks arrive on schedule at every control tick without buffer starvation (i.e., zero deadline-missed steps).

\subsection{Serving Load Capacity and Theoretical Saturation Limits}
\label{sec:rq1}

We evaluate open-loop serving dynamics and throughput saturation under synthetic Poisson arrival traces across load intensities (60\,s warm-up, 300\,s measurement, max batch size 32, client in-flight limit 256). Each point in Figure~\ref{fig:rq1} is the average over 3 random seeds (per-seed breakdowns in Appendix~\ref{app:openloop_per_seed}). Client requests carry representative observation contexts and fixed noise seeds over HTTP to evaluate server-side queuing latency, request throughput, and drop rates under controlled arrival pressure. \textsc{Rondo} operates with dynamic bucketing and original-arrival FCFS (Section~\ref{sec:dynamic_bucketing}), dynamically entering and exiting bucketing based on calibrated workload thresholds (Section~\ref{sec:implementation}); under stationary Poisson arrivals at a constant offered rate, bucketing remains active once triggered because arrival pressure stays consistently above the deactivation threshold.

\begin{figure}[!t]
\centering
\includegraphics[width=0.93\textwidth]{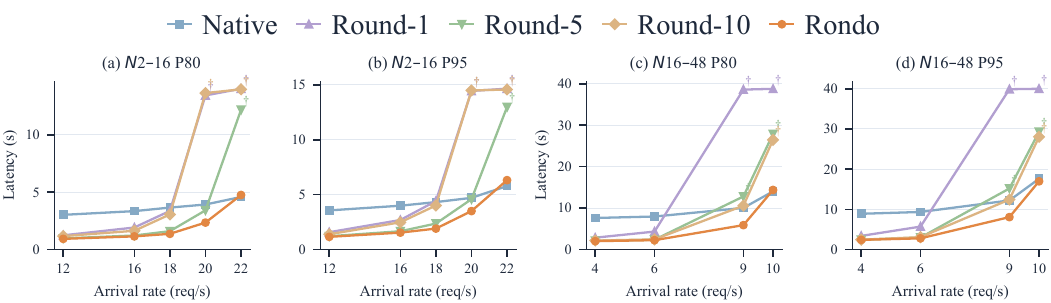}
\vspace{-5pt}
\caption{Open-loop P80 and P95 response latency across arrival rates for $N2$--$16$ (a--b) and $N16$--$48$ (c--d). \textsc{Rondo} uses dynamic bucketing with original-arrival FCFS. $\dagger$: nonzero client drops; dropped arrivals are excluded from latency.}
\label{fig:rq1}
\vspace{-6pt}
\end{figure}

\paragraph{Mitigating Head-of-Line Blocking at Moderate Load.}
As shown in Figure~\ref{fig:rq1}, \textsc{Rondo} consistently delivers lower P80 and P95 latencies than Native across non-saturating regimes. Under moderate traffic (12--18\,req/s on $N2$--$16$; 4--6\,req/s on $N16$--$48$), Native's monolithic execution locks NPUs, stranding short requests behind long ones (head-of-line blocking). In contrast, \textsc{Rondo}'s resumable execution co-batches diverse step counts so shorter requests complete early and return actions immediately. At 4\,req/s under $N16$--$48$, \textsc{Rondo} cuts P80 latency from 7.611 to 2.019\,s (\textbf{73.5\% reduction}) and P95 from 8.896 to 2.407\,s (\textbf{72.9\% reduction}). At 12\,req/s on $N2$--$16$, \textsc{Rondo} cuts P80 by \textbf{69.2\%} (3.023 to 0.930\,s).

\paragraph{Host Dispatch Bottleneck vs.\ Segment Amortization at High Load.}
Approaching capacity (18--22\,req/s on $N2$--$16$; 9--10\,req/s on $N16$--$48$), Round-1 ($L=1$) suffers severe host dispatch bottlenecks: single-step preemption forces the host to traverse queues and launch kernels every step, starving NPUs. On $N2$--$16$, Round-1 and Round-10 collapse at 20\,req/s (P95 of 14.44\,s and 14.49\,s with 266 and 432 drops, respectively); Round-5 collapses at 22\,req/s (12.98\,s, 323 drops). On $N16$--$48$ at 9\,req/s, Round-1 collapses to 39.89\,s with 601 drops (40.00\,s / 949 drops at 10\,req/s), while Round-5/10 degrade to 28--29\,s with $>100$ drops at 10\,req/s. In contrast, \textsc{Rondo}'s completion segmentation ($L(B)=\min r_i$) amortizes dispatch over multi-step kernels. Combined with dynamic bucketing ($w=10$ on $N2$--$16$, $w=16$ on $N16$--$48$), \textsc{Rondo} sustains flat latency (P95 of 6.32\,s at 22\,req/s on $N2$--$16$; 16.97\,s at 10\,req/s on $N16$--$48$) with \textbf{zero client drops}.

\subsection{Closed-Loop Multi-Robot Simulation under Strict Real-Time Control}
\label{sec:rq2}

We deploy our serving engine into closed-loop LIBERO simulation across three concurrency tiers: $C \in \{24, 32, 48\}$ concurrent robots, evaluating Goal SR and Cadence SR (defined in Section~\ref{sec:setup}). All results report the mean $\pm$ standard deviation over 5 random seeds (per-seed breakdowns in Appendix~\ref{app:per_seed}). We compare 6 methods: \textbf{Native}, \textbf{Kairos}, three \textbf{Round-$K$} ablations ($K\in\{1,5,10\}$), and \textbf{\textsc{Rondo}}.

\begin{figure}[!t]
\centering
\includegraphics[width=\textwidth]{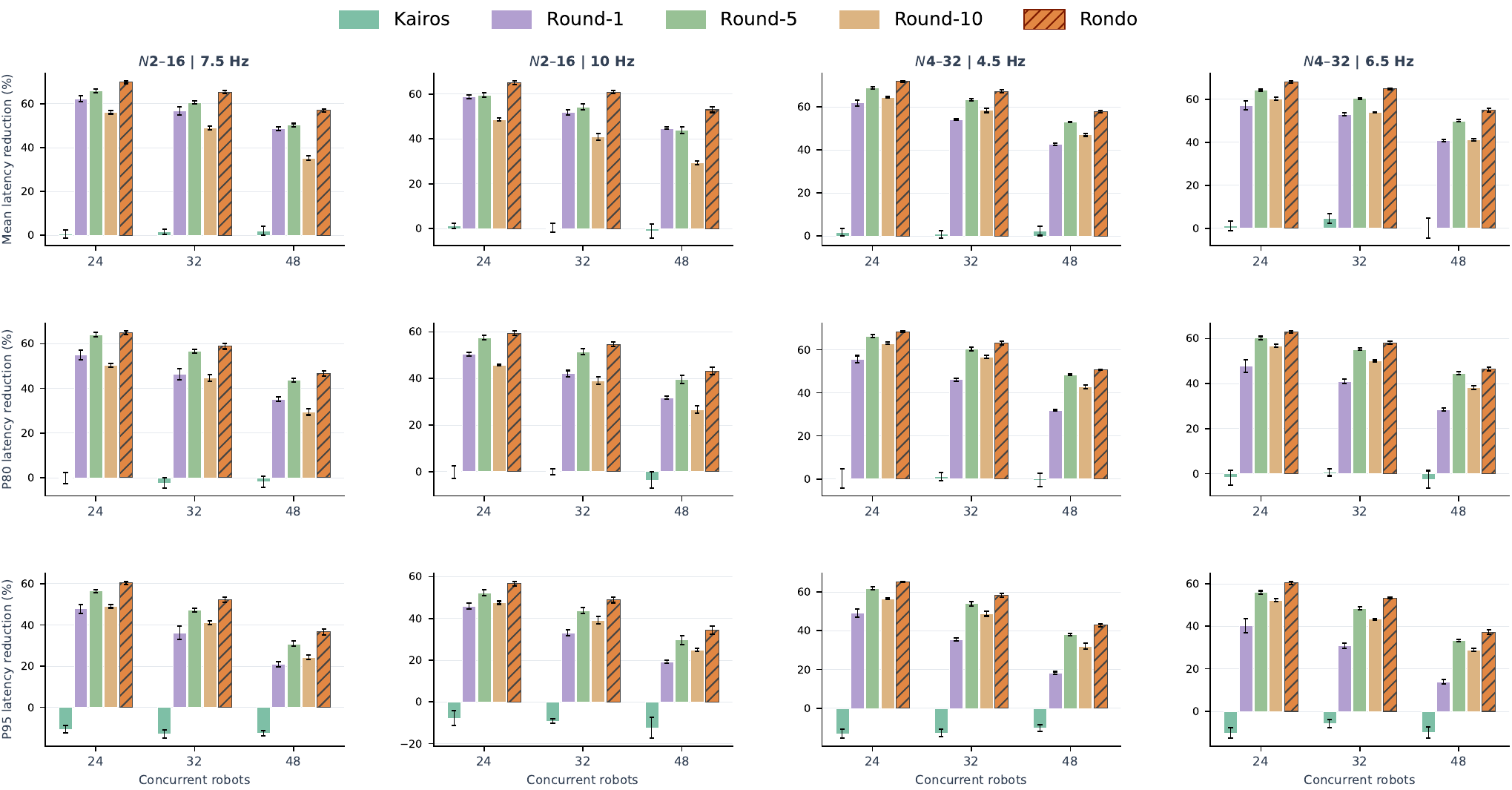}
\vspace{-5pt}
\caption{Latency reduction relative to Native across $C \in \{24, 32, 48\}$ concurrent robots. Rows: mean, P80, and P95 latency reduction (\%). Higher is better. Native is the reference (0\%) and omitted. Kairos achieves near-zero reduction due to its monolithic backend.}
\label{fig:rq2_latency}
\vspace{-6pt}
\end{figure}

\begin{figure}[!t]
\centering
\includegraphics[width=\textwidth]{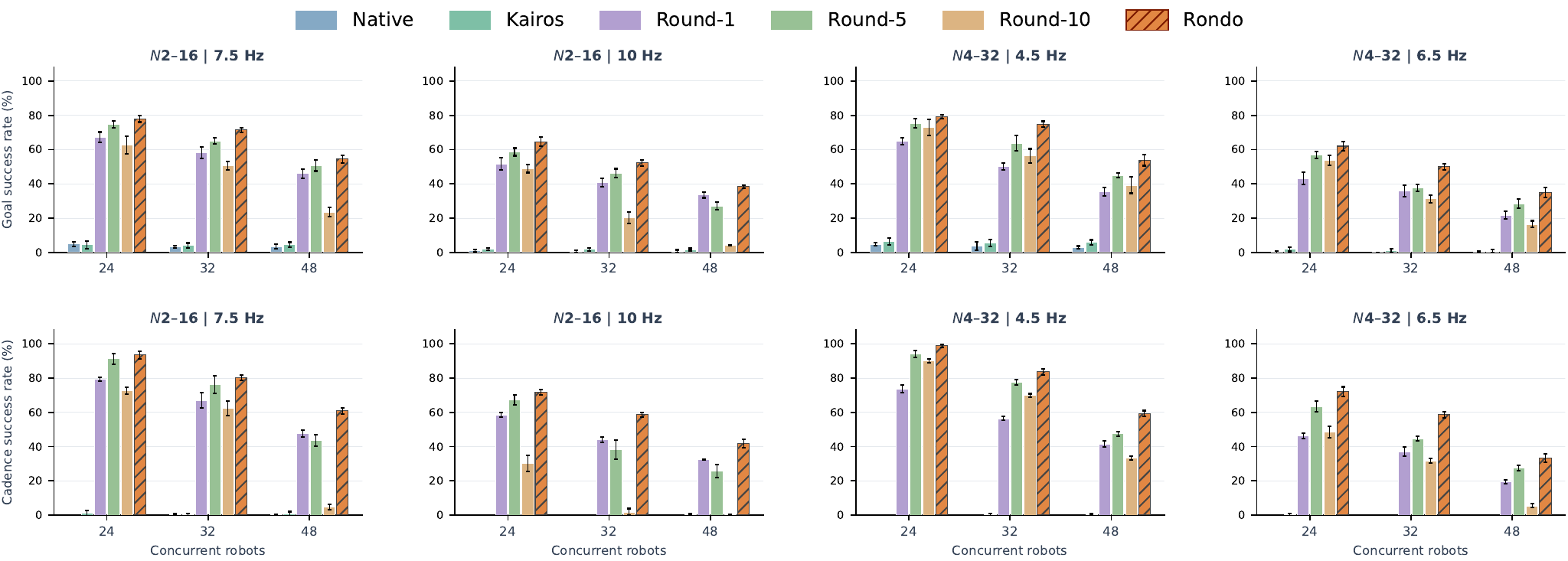}
\vspace{-5pt}
\caption{Absolute Goal SR and Cadence SR across $C \in \{24, 32, 48\}$ concurrent robots. Cadence SR is the fraction of episodes for which the initial request meets its budget and an action is available at every scheduled control tick. Native and Kairos collapse to near-zero due to buffer starvation.}
\label{fig:rq2_success}
\vspace{-6pt}
\end{figure}

\paragraph{Latency Reduction (Figure~\ref{fig:rq2_latency}).}
Compared to Native, \textsc{Rondo} achieves the highest latency reduction across all conditions and percentiles. At $C=24$ ($N4$--$32$, 4.5\,Hz), \textsc{Rondo} reduces mean latency by $71.8\%$, P80 by $68.4\%$, and P95 by $65.2\%$. Under heavier load ($C=48$), \textsc{Rondo} still achieves $57.8\%$ mean and $42.8\%$ P95 reduction, outperforming all Round-$K$ variants. At $C=32$, \textsc{Rondo} sustains $61$--$67\%$ mean and $58.4\%$ P95 reduction. Kairos achieves near-zero improvement ($< 2\%$) since its monolithic backend cannot avoid same-$N$ queue fragmentation.

\paragraph{Success Rates (Figure~\ref{fig:rq2_success}).}
\textsc{Rondo} achieves $79.1\%$ Goal SR at $C=24$ ($N4$--$32$, 4.5\,Hz), $74.9\%$ at $C=32$, and $53.7\%$ at $C=48$. Under $N2$--$16$ at 7.5\,Hz, \textsc{Rondo} reaches $77.9\%$ ($C=24$), $71.4\%$ ($C=32$), and $54.4\%$ ($C=48$). Crucially, \textsc{Rondo} consistently outperforms the strongest fixed-length baseline across all settings: by $+11.2$\,pp at $C=32$ ($74.9\%$ vs.\ $63.7\%$ for Round-5), and by $+5.6$\,pp at $C=48$, 10.0\,Hz ($38.4\%$ vs.\ $32.8\%$ for Round-1, whereas Round-10 collapses to $4.1\%$). Monolithic baselines collapse below $5\%$ across all conditions, where \textsc{Rondo} delivers up to a $74.4$\,pp advantage ($16.8\times$). In Cadence SR, \textsc{Rondo} achieves $93.4\%\text{--}98.8\%$ at $C=24$ and sustains $41.7\%$ at $C=48$ (10.0\,Hz), while monolithic baselines collapse to near-zero ($<1\%$).

\begin{figure}[!t]
\centering
\includegraphics[width=\textwidth]{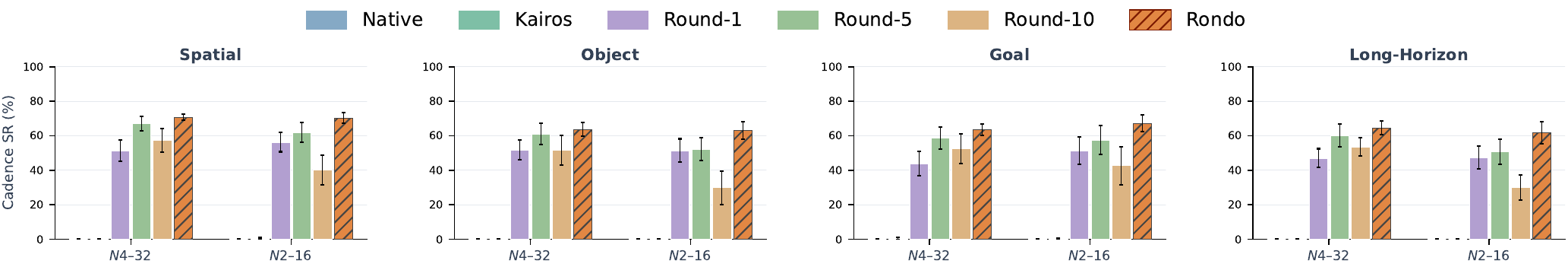}
\vspace{-5pt}
\caption{Per-task suite Cadence SR across four LIBERO categories. X-axis groups by step-budget distribution. \textsc{Rondo} consistently outperforms Round-$K$ ablations, with the gap most pronounced on Long-Horizon tasks.}
\label{fig:rq2_suite}
\vspace{-6pt}
\end{figure}

\paragraph{Per-Task Suite Analysis (Figure~\ref{fig:rq2_suite}).}
Across all four LIBERO suites, \textsc{Rondo} consistently achieves the highest Cadence SR. On Long-Horizon tasks, \textsc{Rondo} achieves $64.5\%$ ($N4$--$32$) and $61.6\%$ ($N2$--$16$) Cadence SR, outperforming Round-10 ($53.4\%$ and $30.0\%$). On Goal tasks, \textsc{Rondo} reaches $63.5\%\text{--}67.1\%$ while Native collapses to near-zero; the ordering (\textsc{Rondo} $>$ Round-5 $>$ Round-1 $>$ Round-10 $\gg$ Native/Kairos) holds across all suites.

\begin{figure}[!t]
\centering
\includegraphics[width=\textwidth]{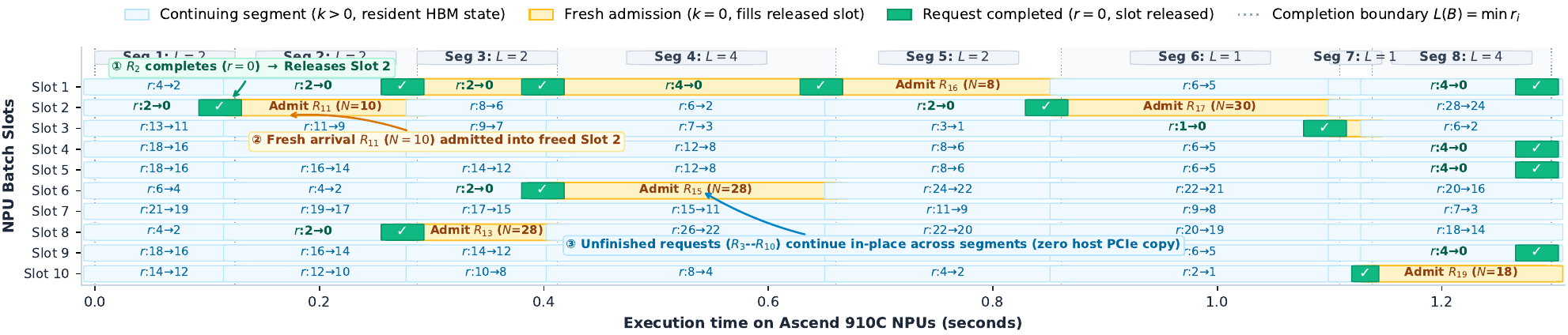}
\vspace{-5pt}
\caption{Real NPU batch slot execution trace under \textsc{Rondo} ($N4$--$32$, 10\,req/s). Rows are physical execution slots: when a request completes ($r=0$, green cap), its slot is freed and filled by a fresh arrival (amber), while continuing requests advance in-place across segment boundaries without host intervention.}
\label{fig:sched_trace}
\vspace{-6pt}
\end{figure}

\paragraph{NPU Scheduling Trace (Figure~\ref{fig:sched_trace}).}
Figure~\ref{fig:sched_trace} visualizes NPU batch-slot execution under \textsc{Rondo} ($N4$--$32$, 10\,req/s). Each row tracks a slot: when a request completes ($r=0$, green \checkmark), its slot is freed and filled by a fresh arrival (amber, \textcircled{1}--\textcircled{2}), while continuing requests advance in-place without host PCIe transfers (\textcircled{3}). This confirms that completion segmentation ($L=\min r_i$) deterministically releases capacity.

\subsection{Host Scheduling Overhead}
\label{sec:rq4}

\begin{figure}[!t]
\centering
\includegraphics[width=\textwidth]{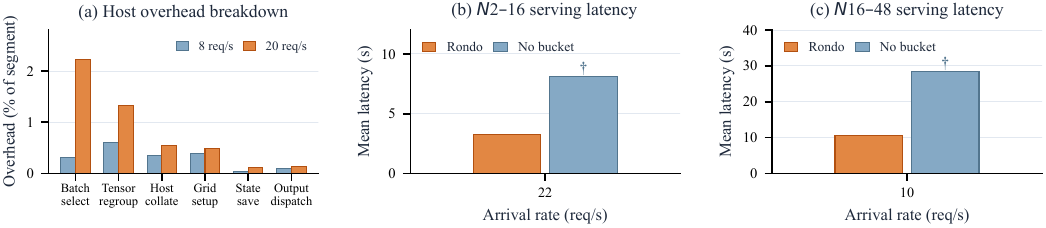}
\vspace{-5pt}
\caption{Host overhead breakdown (\% of segment compute time) under $N2$--$16$ (a) and saturation bucketing ablations for $N2$--$16$ at 22\,req/s (b) and $N16$--$48$ at 10\,req/s (c; $\dagger$: client drops). Dynamic bucketing prevents 1-step degradation and queuing collapse under high load.}
\label{fig:ablation}
\vspace{-6pt}
\end{figure}

\paragraph{Host Scheduling Overhead.}
Figure~\ref{fig:ablation}a decomposes host overhead under $N2$--$16$ at 8 and 20\,req/s: across all components---selection ($0.3\%\text{--}2.2\%$), regrouping ($0.6\%\text{--}1.3\%$), collation ($0.4\%\text{--}0.5\%$), grid setup ($0.4\%\text{--}0.5\%$), state save ($0.04\%\text{--}0.1\%$), and dispatch ($0.1\%$)---overheads remain negligible. Total overhead is merely $1.8\%$ (2.8\,ms at 8\,req/s) to $4.8\%$ (7.4\,ms at 20\,req/s) of segment execution ($\approx 152$\,ms), leaving $>95\%$ for NPU denoising. Over an average request lifetime (522\,ms), cumulative scheduling is only $2.5\%$ (13\,ms), preserving $87.0\%$ for pure action denoising.

\subsection{Component Ablations}
\label{sec:rq3}

\paragraph{Dynamic Bucketing in Saturation Regimes.}
Figure~\ref{fig:ablation}b--c compares \textsc{Rondo} against \emph{No bucket} under synthetic arrivals (Appendix~\ref{app:openloop_per_seed}). Without bucketing, mixing finishing ($r_i=1$) with deep continuations collapses segments to $L=1$, triggering dispatch storms. On $N16$--$48$ at 10\,req/s (Figure~\ref{fig:ablation}c), unbucketed latency reaches 28.39\,s with 13.8\% drops (423 drops); dynamic bucketing ($w=16$) cuts latency by \textbf{63.2\%} to 10.46\,s with zero drops. On $N2$--$16$ at 22\,req/s (Figure~\ref{fig:ablation}b), bucketing cuts latency by \textbf{59.5\%} (8.08 to 3.27\,s) and eliminates all 63 drops.

\section{Conclusion}
\label{sec:conclusion}

We presented \textsc{Rondo}, a segment-level continuous batching framework for multi-tenant Flow-VLA serving. By adapting zero-copy resumable execution and terminating segments at earliest completion boundaries, \textsc{Rondo} balances batch compute efficiency against prompt action delivery for robot control cadences. On 8 Ascend 910C NPUs with $\pi_{0.5}$, \textsc{Rondo} cuts latency by up to 73.5\% and achieves up to $79.1\%$ goal success rate across 16--48 concurrent robots (outperforming the best fixed-length baselines by up to $11.2$\,pp in Goal SR), establishing a scalable systems foundation for embodied intelligence. 

\setlength{\bibsep}{3.5pt}
\bibliographystyle{iclr2027_conference}
\bibliography{references}

\clearpage
\appendix

\section{Per-Seed Open-Loop Results}
\label{app:openloop_per_seed}

Tables~\ref{tab:openloop_per_seed_n2} and~\ref{tab:openloop_per_seed_n48} report individual results for each of the 3 random seeds across all methods under open-loop Poisson arrival stress testing for $N2$--$16$ (16--22\,req/s) and $N16$--$48$ (4--10\,req/s).

\begin{table}[ht]
\centering
\caption{Per-seed open-loop stress testing results for $N2--16$ across arrival rates (3 seeds). All latencies in seconds. $\dagger$: nonzero client drops.}
\label{tab:openloop_per_seed_n2}
\fontsize{6.5}{8}\selectfont
\begin{tabular*}{\textwidth}{@{\extracolsep{\fill}}ll ccc ccc ccc cc}
\toprule
 & & \multicolumn{3}{c}{Seed 1 (20261106)} & \multicolumn{3}{c}{Seed 2 (20261107)} & \multicolumn{3}{c}{Seed 3 (20261108)} & \multicolumn{2}{c}{3-Seed Average} \\
\cmidrule{3-5} \cmidrule{6-8} \cmidrule{9-11} \cmidrule{12-13}
Rate & Method & P80 & P95 & Mean & P80 & P95 & Mean & P80 & P95 & Mean & P80 & P95 \\
\midrule
16 & Native & 3.34 & 3.99 & 2.30 & 3.45 & 4.13 & 2.38 & 3.26 & 3.86 & 2.26 & 3.35 & 3.99 \\
 & Round-1 & 1.92 & 2.68 & 1.32 & 1.96 & 2.82 & 1.35 & 1.88 & 2.56 & 1.29 & 1.92 & 2.69 \\
 & Round-5 & 1.19 & 1.55 & 0.89 & 1.25 & 1.74 & 0.95 & 1.23 & 1.71 & 0.93 & 1.22 & 1.67 \\
 & Round-10 & 1.62 & 2.20 & 1.26 & 1.59 & 2.23 & 1.23 & 1.70 & 3.01 & 1.36 & 1.63 & 2.48 \\
 & No bucket & 1.13 & 1.50 & 0.82 & 1.14 & 1.56 & 0.82 & 1.20 & 1.63 & 0.85 & 1.16 & 1.56 \\
 & Rondo & 1.15 & 1.52 & 0.82 & 1.15 & 1.58 & 0.83 & 1.15 & 1.51 & 0.81 & 1.15 & 1.54 \\
\cmidrule{1-13}
18 & Native & 3.72 & 4.41 & 2.54 & 3.66 & 4.32 & 2.51 & 3.58 & 4.24 & 2.49 & 3.66 & 4.32 \\
 & Round-1 & 2.58 & 3.47 & 1.78 & 3.29 & 4.32 & 2.30 & 4.23 & 5.46 & 2.84 & 3.36 & 4.42 \\
 & Round-5 & 1.53 & 2.14 & 1.14 & 1.75 & 2.82 & 1.29 & 1.52 & 2.13 & 1.13 & 1.60 & 2.37 \\
 & Round-10 & 2.39 & 3.28 & 1.77 & 3.88 & 4.91 & 2.81 & 2.91 & 3.83 & 2.12 & 3.06 & 4.01 \\
 & No bucket & 1.42 & 2.08 & 1.02 & 1.46 & 2.09 & 1.03 & 1.41 & 2.05 & 1.00 & 1.43 & 2.07 \\
 & Rondo & 1.31 & 1.80 & 0.94 & 1.43 & 2.07 & 1.01 & 1.37 & 1.86 & 0.95 & 1.37 & 1.91 \\
\cmidrule{1-13}
20 & Native & 3.87 & 4.70 & 2.67 & 3.91 & 4.64 & 2.68 & 3.98 & 4.78 & 2.76 & 3.92 & 4.71 \\
 & Round-1 & 12.61 & 13.78$^\dagger$ & 9.64 & 13.36 & 14.17$^\dagger$ & 11.52 & 14.31 & 15.37$^\dagger$ & 12.91 & 13.43 & 14.44$^\dagger$ \\
 & Round-5 & 2.74 & 3.69 & 1.90 & 4.03 & 5.13 & 3.03 & 3.48 & 4.94 & 2.44 & 3.41 & 4.58 \\
 & Round-10 & 13.43 & 14.30$^\dagger$ & 12.39 & 13.93 & 14.76$^\dagger$ & 13.04 & 13.55 & 14.41$^\dagger$ & 12.37 & 13.64 & 14.49$^\dagger$ \\
 & No bucket & 2.16 & 3.14 & 1.46 & 2.27 & 3.05 & 1.56 & 2.29 & 3.28 & 1.57 & 2.24 & 3.15 \\
 & Rondo & 2.08 & 2.80 & 1.41 & 2.50 & 3.92 & 1.84 & 2.46 & 3.79 & 1.79 & 2.35 & 3.50 \\
\cmidrule{1-13}
22 & Native & 4.57 & 6.00 & 3.20 & 4.79 & 6.04 & 3.31 & 4.39 & 5.30 & 3.00 & 4.58 & 5.78 \\
 & Round-1 & 13.82 & 14.54$^\dagger$ & 12.92 & 13.86 & 14.47$^\dagger$ & 12.99 & 14.36 & 14.95$^\dagger$ & 13.47 & 14.01 & 14.65$^\dagger$ \\
 & Round-5 & 12.45 & 13.26$^\dagger$ & 11.68 & 12.03 & 12.83$^\dagger$ & 10.81 & 12.03 & 12.85$^\dagger$ & 10.26 & 12.17 & 12.98$^\dagger$ \\
 & Round-10 & 13.91 & 14.54$^\dagger$ & 13.07 & 13.84 & 14.41$^\dagger$ & 13.07 & 14.13 & 14.78$^\dagger$ & 13.32 & 13.96 & 14.57$^\dagger$ \\
 & No bucket & 11.33 & 12.22$^\dagger$ & 10.20 & 10.73 & 11.98$^\dagger$ & 8.57 & 8.87 & 10.45 & 5.48 & 10.31 & 11.55$^\dagger$ \\
 & Rondo & 5.34 & 7.06 & 3.59 & 4.62 & 6.22 & 3.27 & 4.30 & 5.67 & 2.96 & 4.75 & 6.32 \\
\bottomrule
\end{tabular*}
\end{table}

\begin{table}[ht]
\centering
\caption{Per-seed open-loop stress testing results for $N16--48$ across arrival rates (3 seeds). All latencies in seconds. $\dagger$: nonzero client drops.}
\label{tab:openloop_per_seed_n48}
\fontsize{6.5}{8}\selectfont
\begin{tabular*}{\textwidth}{@{\extracolsep{\fill}}ll ccc ccc ccc cc}
\toprule
 & & \multicolumn{3}{c}{Seed 1 (20261106)} & \multicolumn{3}{c}{Seed 2 (20261107)} & \multicolumn{3}{c}{Seed 3 (20261108)} & \multicolumn{2}{c}{3-Seed Average} \\
\cmidrule{3-5} \cmidrule{6-8} \cmidrule{9-11} \cmidrule{12-13}
Rate & Method & P80 & P95 & Mean & P80 & P95 & Mean & P80 & P95 & Mean & P80 & P95 \\
\midrule
4 & Native & 7.48 & 8.70 & 5.26 & 7.51 & 8.65 & 5.24 & 7.85 & 9.34 & 5.55 & 7.61 & 8.90 \\
 & Round-1 & 2.48 & 3.04 & 1.86 & 3.57 & 4.02 & 2.63 & 2.53 & 3.12 & 1.90 & 2.86 & 3.39 \\
 & Round-5 & 2.16 & 2.46 & 1.66 & 2.13 & 2.45 & 1.65 & 2.03 & 2.31 & 1.57 & 2.11 & 2.41 \\
 & Round-10 & 2.15 & 2.44 & 1.67 & 2.19 & 2.48 & 1.69 & 2.16 & 2.45 & 1.67 & 2.17 & 2.46 \\
 & No bucket & 2.00 & 2.37 & 1.53 & 2.18 & 2.66 & 1.68 & 2.08 & 2.51 & 1.60 & 2.09 & 2.51 \\
 & Rondo & 2.08 & 2.46 & 1.60 & 2.00 & 2.39 & 1.55 & 1.99 & 2.38 & 1.54 & 2.02 & 2.41 \\
\cmidrule{1-13}
6 & Native & 8.11 & 9.41 & 5.57 & 7.83 & 9.19 & 5.33 & 7.93 & 9.43 & 5.50 & 7.96 & 9.35 \\
 & Round-1 & 4.69 & 6.15 & 3.34 & 3.95 & 5.37 & 2.85 & 4.34 & 5.60 & 3.30 & 4.33 & 5.70 \\
 & Round-5 & 2.41 & 2.89 & 1.87 & 2.41 & 3.43 & 1.95 & 2.29 & 2.65 & 1.79 & 2.37 & 2.99 \\
 & Round-10 & 2.37 & 2.77 & 1.85 & 2.62 & 3.78 & 2.09 & 2.34 & 2.69 & 1.82 & 2.44 & 3.08 \\
 & No bucket & 2.40 & 2.95 & 1.82 & 2.18 & 2.76 & 1.69 & 2.28 & 2.78 & 1.75 & 2.29 & 2.83 \\
 & Rondo & 2.31 & 2.91 & 1.78 & 2.25 & 2.73 & 1.71 & 2.21 & 2.71 & 1.70 & 2.26 & 2.78 \\
\cmidrule{1-13}
9 & Native & 11.20 & 14.04 & 7.83 & 9.45 & 11.08 & 6.47 & 9.46 & 11.53 & 6.55 & 10.04 & 12.21 \\
 & Round-1 & 38.93 & 40.22$^\dagger$ & 37.10 & 38.03 & 39.43$^\dagger$ & 33.55 & 38.76 & 40.01$^\dagger$ & 36.20 & 38.57 & 39.89$^\dagger$ \\
 & Round-5 & 26.80 & 28.65$^\dagger$ & 21.61 & 5.73 & 9.46 & 4.32 & 5.87 & 7.46 & 4.41 & 12.80 & 15.19$^\dagger$ \\
 & Round-10 & 21.16 & 22.94 & 17.45 & 4.92 & 7.19 & 3.67 & 5.63 & 7.16 & 4.17 & 10.57 & 12.43 \\
 & No bucket & 30.74 & 31.97$^\dagger$ & 27.14 & 21.08 & 27.91$^\dagger$ & 15.24 & 18.06 & 21.81 & 14.89 & 23.30 & 27.23$^\dagger$ \\
 & Rondo & 7.23 & 9.39 & 5.39 & 5.36 & 8.17 & 4.21 & 5.07 & 6.64 & 3.90 & 5.89 & 8.07 \\
\cmidrule{1-13}
10 & Native & 14.65 & 18.53 & 10.23 & 15.79 & 19.65 & 10.87 & 11.63 & 14.63 & 8.02 & 14.02 & 17.60 \\
 & Round-1 & 39.42 & 40.68$^\dagger$ & 37.70 & 38.42 & 39.61$^\dagger$ & 36.42 & 38.42 & 39.69$^\dagger$ & 36.74 & 38.75 & 40.00$^\dagger$ \\
 & Round-5 & 28.49 & 29.64$^\dagger$ & 24.95 & 28.39 & 30.15$^\dagger$ & 22.38 & 26.76 & 28.09$^\dagger$ & 23.38 & 27.88 & 29.29$^\dagger$ \\
 & Round-10 & 27.60 & 28.60$^\dagger$ & 23.94 & 27.15 & 28.92$^\dagger$ & 20.08 & 24.58 & 26.61$^\dagger$ & 20.60 & 26.44 & 28.05$^\dagger$ \\
 & No bucket & 31.76 & 33.07$^\dagger$ & 28.99 & 31.29 & 32.67$^\dagger$ & 27.04 & 31.04 & 31.98$^\dagger$ & 29.15 & 31.37 & 32.57$^\dagger$ \\
 & Rondo & 15.09 & 17.67 & 11.61 & 15.33 & 17.87 & 10.53 & 12.67 & 15.38 & 9.24 & 14.37 & 16.97 \\
\bottomrule
\end{tabular*}
\end{table}

\clearpage
\section{Per-Seed Closed-Loop Results}
\label{app:per_seed}

Tables~\ref{tab:per_seed_16}--\ref{tab:per_seed_48} report individual results for each of the 5 random seeds across all methods under the full-50 RTC protocol, grouped by concurrency level ($C \in \{16, 24, 32, 48\}$).

\begin{table}[ht]
\centering
\caption{Per-seed results at $C=16$ concurrent robots (5 seeds). Goal SR (\%) / Cadence SR (\%) / Mean Latency (s). \textbf{Total Ep} reports the total completed episode denominator across the 5 seeds (with average per seed in parentheses).}
\label{tab:per_seed_16}
\fontsize{6.5}{8}\selectfont
\begin{tabular*}{\textwidth}{@{\extracolsep{\fill}}cclccccccc}
\toprule
$N$ & Hz & Method & s1 & s2 & s3 & s4 & s5 & 5-Seed Avg & Total Ep \\
\midrule
$N$4--32 & 4.5 & Native & 8/0/8.86 & 3/0/9.11 & 3/0/9.24 & 0/0/9.07 & 3/0/8.73 & 3/0/9.00 & 185 (37) \\
 &  & Kairos & 8/3/9.14 & 0/0/8.95 & 3/0/8.81 & 3/0/9.08 & 8/3/9.05 & 4/1/9.00 & 184 (37) \\
 &  & Round-1 & 77/87/2.97 & 73/88/2.94 & 75/90/2.97 & 67/87/2.95 & 67/89/2.97 & 72/88/2.96 & 262 (52) \\
 &  & Round-5 & 63/100/2.55 & 67/100/2.67 & 63/100/2.59 & 61/100/2.65 & 67/100/2.60 & 64/100/2.61 & 260 (52) \\
 &  & Round-10 & 69/100/2.92 & 72/98/2.89 & 72/96/2.92 & 75/96/2.90 & 64/100/2.91 & 70/98/2.91 & 267 (53) \\
 &  & Rondo & 69/100/2.45 & 75/100/2.37 & 68/100/2.43 & 72/100/2.40 & 70/100/2.42 & 71/100/2.41 & 272 (54) \\
\cmidrule{3-10}
 & 6.5 & Native & 0/0/7.74 & 2/0/8.03 & 0/0/8.09 & 0/0/8.09 & 0/0/7.87 & 0/0/7.97 & 219 (44) \\
 &  & Kairos & 0/0/7.88 & 2/0/8.01 & 0/0/8.13 & 2/0/7.82 & 0/0/7.95 & 1/0/7.96 & 207 (41) \\
 &  & Round-1 & 59/66/2.92 & 58/63/2.93 & 59/61/2.98 & 57/61/2.93 & 52/59/2.98 & 57/62/2.95 & 279 (56) \\
 &  & Round-5 & 62/80/2.58 & 63/81/2.64 & 60/83/2.59 & 64/82/2.59 & 66/81/2.61 & 63/81/2.60 & 297 (59) \\
 &  & Round-10 & 49/73/3.06 & 54/73/3.06 & 48/72/3.04 & 52/73/3.02 & 52/74/3.03 & 51/73/3.05 & 271 (54) \\
 &  & Rondo & 65/77/2.38 & 65/81/2.39 & 68/82/2.36 & 72/81/2.39 & 66/77/2.42 & 67/80/2.39 & 320 (64) \\
\midrule
$N$2--16 & 7.5 & Native & 6/0/5.09 & 0/0/5.35 & 2/0/5.16 & 4/0/5.26 & 4/2/5.23 & 3/0/5.22 & 229 (46) \\
 &  & Kairos & 7/2/5.18 & 2/2/5.24 & 0/0/5.16 & 4/4/5.17 & 6/2/5.14 & 4/2/5.18 & 229 (46) \\
 &  & Round-1 & 72/91/1.67 & 82/92/1.61 & 72/88/1.67 & 80/98/1.64 & 68/91/1.67 & 75/92/1.65 & 389 (78) \\
 &  & Round-5 & 77/100/1.63 & 73/97/1.65 & 74/100/1.62 & 68/97/1.64 & 66/97/1.67 & 72/98/1.64 & 393 (79) \\
 &  & Round-10 & 76/90/2.04 & 64/85/2.01 & 71/84/2.02 & 72/86/2.08 & 68/89/2.03 & 70/87/2.04 & 392 (78) \\
 &  & Rondo & 70/100/1.40 & 78/100/1.41 & 78/99/1.43 & 76/99/1.44 & 78/99/1.42 & 76/99/1.42 & 416 (83) \\
\cmidrule{3-10}
 & 10.0 & Native & 2/0/4.50 & 5/0/4.50 & 2/0/4.56 & 2/0/4.60 & 3/0/4.43 & 3/0/4.52 & 318 (64) \\
 &  & Kairos & 2/0/4.52 & 2/0/4.41 & 0/0/4.34 & 3/0/4.47 & 0/0/4.42 & 1/0/4.43 & 314 (63) \\
 &  & Round-1 & 65/73/1.65 & 60/71/1.69 & 54/69/1.66 & 54/70/1.71 & 58/70/1.69 & 58/70/1.68 & 441 (88) \\
 &  & Round-5 & 64/79/1.64 & 64/79/1.61 & 66/79/1.64 & 66/71/1.69 & 70/81/1.61 & 66/78/1.64 & 461 (92) \\
 &  & Round-10 & 56/73/2.22 & 54/67/2.20 & 51/66/2.22 & 48/41/2.27 & 52/66/2.16 & 52/63/2.21 & 410 (82) \\
 &  & Rondo & 74/80/1.43 & 71/76/1.46 & 67/82/1.43 & 66/78/1.46 & 69/82/1.44 & 69/80/1.44 & 460 (92) \\
\bottomrule
\end{tabular*}
\end{table}

\begin{table}[ht]
\centering
\caption{Per-seed results at $C=24$ concurrent robots (5 seeds). Goal SR (\%) / Cadence SR (\%) / Mean Latency (s). \textbf{Total Ep} reports the total completed episode denominator across the 5 seeds (with average per seed in parentheses).}
\label{tab:per_seed_24}
\fontsize{6.5}{8}\selectfont
\begin{tabular*}{\textwidth}{@{\extracolsep{\fill}}cclccccccc}
\toprule
$N$ & Hz & Method & s1 & s2 & s3 & s4 & s5 & 5-Seed Avg & Total Ep \\
\midrule
$N$4--32 & 4.5 & Native & 4/0/9.71 & 5/0/9.59 & 5/0/9.70 & 5/0/9.53 & 4/0/9.67 & 5/0/9.64 & 275 (55) \\
 &  & Kairos & 4/0/9.41 & 6/0/9.62 & 9/0/9.29 & 8/0/9.64 & 6/0/9.37 & 6/0/9.47 & 266 (53) \\
 &  & Round-1 & 63/72/3.72 & 63/73/3.54 & 66/77/3.61 & 68/74/3.60 & 64/73/3.88 & 65/74/3.67 & 365 (73) \\
 &  & Round-5 & 71/96/3.00 & 75/91/3.05 & 78/95/2.94 & 78/93/3.05 & 75/95/3.01 & 75/94/3.01 & 399 (80) \\
 &  & Round-10 & 81/88/3.38 & 70/90/3.44 & 74/90/3.45 & 70/91/3.39 & 71/91/3.44 & 73/90/3.42 & 378 (76) \\
 &  & Rondo & 80/100/2.69 & 80/99/2.71 & 77/98/2.76 & 79/99/2.70 & 80/99/2.71 & 79/99/2.71 & 407 (81) \\
\cmidrule{3-10}
 & 6.5 & Native & 0/0/8.81 & 1/0/8.77 & 0/0/8.55 & 0/0/8.85 & 0/0/8.49 & 0/0/8.69 & 326 (65) \\
 &  & Kairos & 2/0/8.93 & 1/1/8.44 & 3/0/8.48 & 3/0/8.56 & 0/0/8.62 & 2/0/8.60 & 324 (65) \\
 &  & Round-1 & 40/48/4.01 & 48/46/3.72 & 40/48/3.58 & 44/46/3.62 & 43/44/3.68 & 43/46/3.72 & 402 (80) \\
 &  & Round-5 & 57/59/3.10 & 56/62/3.16 & 55/66/3.09 & 56/66/3.09 & 60/65/3.06 & 57/63/3.10 & 429 (86) \\
 &  & Round-10 & 52/51/3.42 & 54/52/3.40 & 51/46/3.47 & 58/49/3.45 & 53/44/3.53 & 54/48/3.45 & 417 (83) \\
 &  & Rondo & 60/72/2.76 & 66/74/2.77 & 63/76/2.72 & 60/71/2.79 & 62/68/2.83 & 62/72/2.78 & 450 (90) \\
\midrule
$N$2--16 & 7.5 & Native & 4/0/5.51 & 3/0/5.55 & 6/0/5.46 & 6/0/5.42 & 6/0/5.42 & 5/0/5.47 & 347 (69) \\
 &  & Kairos & 3/0/5.51 & 7/0/5.34 & 3/0/5.57 & 3/3/5.41 & 7/3/5.37 & 5/1/5.44 & 351 (70) \\
 &  & Round-1 & 63/77/2.12 & 67/79/2.00 & 67/80/2.07 & 70/79/2.14 & 71/80/1.97 & 67/79/2.06 & 554 (111) \\
 &  & Round-5 & 72/87/1.93 & 77/95/1.82 & 74/93/1.87 & 76/89/1.87 & 74/92/1.84 & 75/91/1.87 & 587 (117) \\
 &  & Round-10 & 57/75/2.42 & 64/70/2.41 & 63/75/2.39 & 70/72/2.33 & 58/71/2.44 & 63/73/2.40 & 525 (105) \\
 &  & Rondo & 80/91/1.66 & 79/94/1.65 & 78/97/1.60 & 78/93/1.68 & 75/91/1.67 & 78/93/1.65 & 606 (121) \\
\cmidrule{3-10}
 & 10.0 & Native & 1/0/4.85 & 1/0/4.84 & 0/0/4.84 & 2/0/4.77 & 1/0/4.78 & 1/0/4.82 & 472 (94) \\
 &  & Kairos & 2/0/4.68 & 1/0/4.71 & 3/0/4.77 & 2/0/4.82 & 1/0/4.80 & 2/0/4.76 & 475 (95) \\
 &  & Round-1 & 51/58/2.04 & 49/58/1.96 & 48/60/2.02 & 57/59/1.96 & 54/56/1.97 & 52/58/1.99 & 635 (127) \\
 &  & Round-5 & 61/70/1.91 & 59/66/1.98 & 56/67/1.96 & 60/70/1.89 & 57/63/2.01 & 59/67/1.95 & 651 (130) \\
 &  & Round-10 & 50/31/2.47 & 48/29/2.48 & 45/26/2.49 & 50/28/2.50 & 51/38/2.43 & 49/30/2.47 & 634 (127) \\
 &  & Rondo & 64/74/1.69 & 61/69/1.74 & 67/71/1.70 & 68/73/1.64 & 63/72/1.65 & 65/72/1.69 & 697 (139) \\
\bottomrule
\end{tabular*}
\end{table}

\begin{table}[ht]
\centering
\caption{Per-seed results at $C=32$ concurrent robots (5 seeds). Goal SR (\%) / Cadence SR (\%) / Mean Latency (s). \textbf{Total Ep} reports the total completed episode denominator across the 5 seeds (with average per seed in parentheses).}
\label{tab:per_seed_32}
\fontsize{6.5}{8}\selectfont
\begin{tabular*}{\textwidth}{@{\extracolsep{\fill}}cclccccccc}
\toprule
$N$ & Hz & Method & s1 & s2 & s3 & s4 & s5 & 5-Seed Avg & Total Ep \\
\midrule
$N$4--32 & 4.5 & Native & 0/0/9.92 & 6/0/10.03 & 3/0/9.86 & 4/0/9.79 & 6/0/9.68 & 4/0/9.85 & 337 (67) \\
 &  & Kairos & 7/0/9.79 & 3/0/9.95 & 7/0/9.86 & 6/1/9.52 & 4/0/9.70 & 6/0/9.76 & 344 (69) \\
 &  & Round-1 & 49/58/4.50 & 50/57/4.55 & 54/56/4.46 & 49/56/4.50 & 49/55/4.57 & 50/56/4.51 & 440 (88) \\
 &  & Round-5 & 62/76/3.66 & 63/77/3.58 & 57/80/3.70 & 67/77/3.58 & 69/76/3.54 & 64/77/3.61 & 469 (94) \\
 &  & Round-10 & 59/68/4.22 & 53/70/4.06 & 54/70/4.16 & 53/71/4.05 & 62/69/3.98 & 56/70/4.09 & 470 (94) \\
 &  & Rondo & 78/83/3.29 & 75/83/3.24 & 74/87/3.11 & 74/82/3.21 & 74/83/3.29 & 75/84/3.23 & 506 (101) \\
\cmidrule{3-10}
 & 6.5 & Native & 0/0/9.01 & 0/0/9.49 & 0/0/9.34 & 0/0/9.12 & 0/0/9.45 & 0/0/9.28 & 425 (85) \\
 &  & Kairos & 0/0/9.05 & 2/0/8.97 & 1/0/8.51 & 0/0/8.84 & 1/0/8.95 & 1/0/8.87 & 433 (87) \\
 &  & Round-1 & 33/38/4.40 & 35/40/4.33 & 39/38/4.27 & 33/33/4.41 & 39/37/4.35 & 36/37/4.35 & 485 (97) \\
 &  & Round-5 & 37/45/3.67 & 36/44/3.68 & 39/47/3.63 & 40/43/3.68 & 36/45/3.71 & 38/45/3.67 & 526 (105) \\
 &  & Round-10 & 33/31/4.28 & 31/33/4.26 & 29/30/4.30 & 34/33/4.28 & 29/31/4.26 & 31/32/4.28 & 483 (97) \\
 &  & Rondo & 51/59/3.30 & 49/58/3.23 & 48/59/3.24 & 49/56/3.30 & 52/61/3.24 & 50/59/3.26 & 557 (111) \\
\midrule
$N$2--16 & 7.5 & Native & 4/1/5.64 & 3/0/5.77 & 3/0/5.76 & 3/0/5.74 & 2/0/5.80 & 3/0/5.74 & 465 (93) \\
 &  & Kairos & 5/0/5.66 & 4/0/5.55 & 3/1/5.64 & 5/0/5.71 & 2/0/5.71 & 4/0/5.65 & 460 (92) \\
 &  & Round-1 & 59/67/2.46 & 59/65/2.51 & 63/73/2.35 & 53/61/2.65 & 57/68/2.49 & 58/67/2.49 & 678 (136) \\
 &  & Round-5 & 65/73/2.27 & 63/71/2.32 & 64/72/2.29 & 68/83/2.22 & 66/81/2.23 & 65/76/2.26 & 707 (141) \\
 &  & Round-10 & 49/65/2.90 & 53/55/2.92 & 47/65/2.87 & 52/62/3.01 & 52/65/2.96 & 51/62/2.93 & 631 (126) \\
 &  & Rondo & 72/79/2.02 & 73/81/1.93 & 72/82/1.99 & 71/79/2.04 & 69/80/2.00 & 71/80/1.99 & 746 (149) \\
\cmidrule{3-10}
 & 10.0 & Native & 1/0/5.14 & 1/0/5.02 & 0/0/5.11 & 0/0/5.07 & 2/0/4.88 & 1/0/5.04 & 625 (125) \\
 &  & Kairos & 2/0/4.91 & 2/0/5.00 & 3/0/4.96 & 2/0/5.12 & 1/0/5.12 & 2/0/5.02 & 618 (124) \\
 &  & Round-1 & 42/44/2.48 & 38/43/2.45 & 40/45/2.33 & 39/42/2.46 & 45/46/2.42 & 41/44/2.43 & 787 (157) \\
 &  & Round-5 & 46/37/2.33 & 48/38/2.30 & 50/48/2.20 & 44/34/2.36 & 43/34/2.34 & 46/38/2.31 & 808 (162) \\
 &  & Round-10 & 21/0/2.96 & 18/2/3.01 & 22/5/2.89 & 16/0/3.10 & 24/2/2.96 & 20/2/2.98 & 707 (141) \\
 &  & Rondo & 51/58/2.02 & 51/57/1.94 & 52/58/2.00 & 52/60/1.98 & 55/60/1.93 & 52/59/1.97 & 854 (171) \\
\bottomrule
\end{tabular*}
\end{table}

\begin{table}[ht]
\centering
\caption{Per-seed results at $C=48$ concurrent robots (5 seeds). Goal SR (\%) / Cadence SR (\%) / Mean Latency (s). \textbf{Total Ep} reports the total completed episode denominator across the 5 seeds (with average per seed in parentheses).}
\label{tab:per_seed_48}
\fontsize{6.5}{8}\selectfont
\begin{tabular*}{\textwidth}{@{\extracolsep{\fill}}cclccccccc}
\toprule
$N$ & Hz & Method & s1 & s2 & s3 & s4 & s5 & 5-Seed Avg & Total Ep \\
\midrule
$N$4--32 & 4.5 & Native & 2/0/10.41 & 4/0/10.45 & 3/0/10.29 & 3/0/10.45 & 2/0/10.79 & 3/0/10.48 & 489 (98) \\
 &  & Kairos & 5/1/10.17 & 6/0/10.48 & 8/1/10.14 & 4/0/10.41 & 6/0/9.92 & 6/0/10.22 & 501 (100) \\
 &  & Round-1 & 38/44/5.98 & 34/41/6.03 & 32/40/6.02 & 36/42/5.94 & 37/40/6.06 & 35/41/6.01 & 593 (119) \\
 &  & Round-5 & 47/47/4.93 & 44/50/4.88 & 45/46/4.92 & 44/48/4.93 & 44/47/4.97 & 45/48/4.93 & 642 (128) \\
 &  & Round-10 & 37/32/5.58 & 41/33/5.54 & 43/34/5.53 & 32/33/5.62 & 43/34/5.45 & 39/33/5.54 & 619 (124) \\
 &  & Rondo & 53/60/4.43 & 59/62/4.36 & 51/57/4.47 & 55/59/4.43 & 52/59/4.39 & 54/59/4.42 & 677 (135) \\
\cmidrule{3-10}
 & 6.5 & Native & 1/0/9.14 & 0/0/9.59 & 0/0/9.94 & 0/0/9.79 & 1/0/10.32 & 0/0/9.76 & 670 (134) \\
 &  & Kairos & 0/0/10.13 & 0/0/10.09 & 2/0/9.42 & 0/0/9.94 & 1/0/9.13 & 1/0/9.74 & 650 (130) \\
 &  & Round-1 & 21/18/5.75 & 20/21/5.80 & 21/19/5.85 & 25/20/5.73 & 22/20/5.73 & 22/20/5.77 & 711 (142) \\
 &  & Round-5 & 33/29/4.84 & 27/26/4.85 & 27/29/4.90 & 28/28/4.85 & 27/26/4.96 & 29/27/4.88 & 728 (146) \\
 &  & Round-10 & 16/6/5.77 & 19/7/5.68 & 15/4/5.82 & 18/5/5.71 & 14/6/5.76 & 16/5/5.75 & 682 (136) \\
 &  & Rondo & 36/35/4.34 & 40/37/4.30 & 32/31/4.48 & 34/33/4.47 & 34/31/4.37 & 35/33/4.39 & 753 (151) \\
\midrule
$N$2--16 & 7.5 & Native & 2/0/6.17 & 4/0/6.14 & 5/0/6.07 & 4/0/6.38 & 2/1/6.13 & 3/0/6.18 & 665 (133) \\
 &  & Kairos & 4/1/6.04 & 5/0/6.05 & 4/0/6.06 & 7/3/5.87 & 3/0/6.21 & 5/1/6.05 & 686 (137) \\
 &  & Round-1 & 48/49/3.23 & 48/49/3.11 & 48/49/3.12 & 45/47/3.18 & 42/45/3.23 & 46/48/3.17 & 910 (182) \\
 &  & Round-5 & 46/43/3.06 & 50/41/3.08 & 52/49/3.03 & 50/40/3.14 & 55/45/3.05 & 51/44/3.07 & 940 (188) \\
 &  & Round-10 & 27/4/4.02 & 23/4/3.92 & 22/7/4.05 & 21/3/4.08 & 25/5/3.97 & 23/5/4.01 & 790 (158) \\
 &  & Rondo & 55/62/2.70 & 57/62/2.59 & 53/58/2.66 & 56/62/2.66 & 52/60/2.71 & 54/61/2.66 & 979 (196) \\
\cmidrule{3-10}
 & 10.0 & Native & 2/0/5.73 & 1/0/5.51 & 0/0/5.51 & 0/0/5.51 & 1/0/5.43 & 1/0/5.54 & 892 (178) \\
 &  & Kairos & 1/0/5.71 & 2/1/5.82 & 2/1/5.39 & 2/1/5.52 & 2/1/5.55 & 2/0/5.60 & 897 (179) \\
 &  & Round-1 & 31/33/3.05 & 35/33/3.07 & 33/33/3.04 & 35/32/3.04 & 34/32/3.11 & 34/32/3.06 & 1077 (215) \\
 &  & Round-5 & 27/28/3.15 & 27/20/3.18 & 29/26/3.17 & 29/30/3.00 & 24/25/3.07 & 27/26/3.11 & 1078 (216) \\
 &  & Round-10 & 4/1/3.86 & 4/1/3.98 & 4/0/3.93 & 4/0/3.89 & 4/0/3.94 & 4/0/3.92 & 951 (190) \\
 &  & Rondo & 38/39/2.68 & 40/44/2.57 & 38/41/2.58 & 39/45/2.53 & 38/40/2.66 & 38/42/2.61 & 1140 (228) \\
\bottomrule
\end{tabular*}
\end{table}

\end{document}